\documentclass[letterpaper,10pt]{article}
\usepackage{opticameet3}

\newcommand\authormark[1]{\textsuperscript{#1}}
\usepackage{amsmath,amssymb}
\usepackage[numbers,sort&compress]{natbib}
\usepackage[colorlinks=true,bookmarks=false,citecolor=blue,urlcolor=blue]{hyperref}
\usepackage{setspace,multicol,etoolbox,placeins}
\usepackage[font=small,labelfont=bf,justification=justified,singlelinecheck=false,skip=3pt]{caption}

\apptocmd{\normalsize}{%
  \setlength{\abovedisplayskip}{4pt plus 1pt minus 1pt}%
  \setlength{\belowdisplayskip}{4pt plus 1pt minus 1pt}%
  \setlength{\abovedisplayshortskip}{2pt}%
  \setlength{\belowdisplayshortskip}{2pt}%
}{}{}

\makeatletter
\renewcommand\section{\@startsection{section}{1}{\z@}%
   {-6pt plus -2pt minus -1pt}{3pt}{\normalfont\normalsize\bfseries}}
\makeatother

\AtBeginDocument{%
  \setlength{\paperwidth}{8.5in}%
  \setlength{\paperheight}{11in}%
  \global\pdfpagewidth=\paperwidth
  \global\pdfpageheight=\paperheight

  \addtolength{\textheight}{-0.35in}%
}

\begin{document}

\title{Circuit-Aware Calibration-Driven Adaptive Entanglement Purification for Optical Quantum Data Centers}

% \author{Author name(s)}
% \address{Author affiliation and full address}
% \email{e-mail address}

\author{Seyed Navid Elyasi\authormark{1,*} , Sima Bahrani\authormark{3}, Shahrooz Pouryousef\authormark{2}, Rui Wang\authormark{3}, Dimitra~Simeonidou\authormark{3}, Paolo~Monti\authormark{1}, and Rui~Lin\authormark{1}\vspace{-4pt}}

\address{\authormark{1}Department of Electrical Engineering, Chalmers University of Technology, Gothenburg, Sweden\\
\authormark{2}Department of Computer Science, Chalmers University of Technology, Gothenburg, Sweden\\
\authormark{3}Smart Internet Lab, School of Electrical, Electronic, and Mechanical Engineering, University of Bristol, UK}

\email{\authormark{*}elyasi@chalmers.se} %% email address is required

%% Do not add a copyright statement. Optica will add it.

\begin{abstract}We demonstrate Purify Smart,  a circuit-aware calibration-driven contextual bandit framework for entanglement purification for optical quantum data centers using superconducting hardware emulation. It selects per-gate protocols using calibration, achieving higher distributed-circuit fidelity over fixed strategies. 
\end{abstract}

\section{Introduction}
\begin{figure}[b!]
\centering
\includegraphics[width=\textwidth]{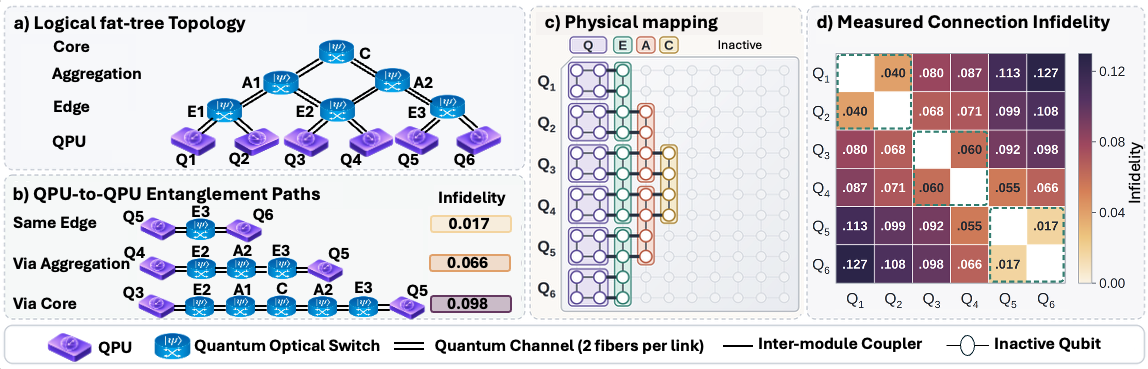}
\caption{Logical and physical model of the distributed quantum computing network: (a) Six QPUs connected through edge, aggregation, and core quantum optical switches in a fat-tree topology, with two fiber rails per logical link; (b) representative QPU-to-QPU routes traversing the edge, aggregation, and core layers, with connection infidelities; (c) qubit allocation to QPU (Q), edge (E), aggregation (A), and core (C) modules, with inactive physical qubits indicated; and (d) pairwise connection infidelity, where darker cells indicate larger errors. Links are represented by mapped hardware couplers.}
\label{fig:arch}
\end{figure}

To achieve quantum advantage, a large number of programmable qubits must operate within a common computing system. Integrating them on a monolithic chip, however, is challenging due to crosstalk errors and increasing qubit-control complexity~\cite{Norris2026MultiModule}. Distributed quantum computing (DQC), which interconnects quantum processing units (QPUs)~\cite{Main2025} with optical networks by distributing entanglement between them, offers an alternative~\cite{Barral2025DQCReview}. %Optical networks are attractive for this purpose, as they can distribute entanglement between distant modules.

Such modularity introduces another challenge: communication-layer errors affect remote quantum gates and, consequently, the final circuit output~\cite{Song2025RemoteEntanglers}. Quantum error correction can suppress these errors but requires substantial physical-qubit overhead. Entanglement purification offers a post-selected alternative, consuming additional Bell pairs rather than a full error-correcting code~\cite{GoogleQAI2025BelowThreshold}. However, its benefit is not guaranteed: each purification round adds noisy operations and delays % leaving other qubits idle.
 %Thus, improving Bell-pair fidelity does not necessarily improve distributed computation
~\cite{Siddhu2025Distillation}. This trade-off is important in quantum data centers (QDCs), where various link quality, error bias, and circuit sensitivity can make the fixed purification strategies suboptimal.

% In this work, we introduce \emph{Purify Smart}, a calibration-driven contextual combinatorial bandit (CCB) that selects the purification method for each remote gate based on circuit and updated hardware information. We emulate a six-QPU network model on superconducting quantum hardware, where the optical network is emulated by mapping onto native couplers, and evaluate the resulting distributed Deutsch--Jozsa circuit. The proposed policy reduces mean circuit infidelity relative to no purification, fixed protocols, random selection, and physics-informed rules that select purification based on circuit and link sensitivities to different Pauli errors for each gate.

In this work, we introduce \emph{Purify Smart}, a single-step reinforcement-learning (RL) framework based on a calibration-driven contextual combinatorial bandit (CCB) that jointly optimizes purification across remote gates. Using circuit sensitivities, hardware calibrations, and measured circuit rewards, it learns without exhaustively testing $6^n$ protocol combinations. We use a previously developed superconducting-hardware testbed to emulate optical QDC interconnects and capture physical device noise without assuming parameterized quantum channels. Purify Smart outperforms no purification, fixed purification protocols, random selection, and physics-informed rule-based strategies, achieving lower mean circuit infidelity.

These results demonstrate that purification should be optimized for end-to-end circuit performance rather than isolated Bell-pair fidelity. Together, our learning framework and hardware-based testbed provide an experimental foundation for adaptive entanglement purification in future optical QDCs.

% \section{System Model}
\section{System Model and Purify Smart Framework}
\begin{figure}[t!]
\centering
\includegraphics[width=\textwidth]{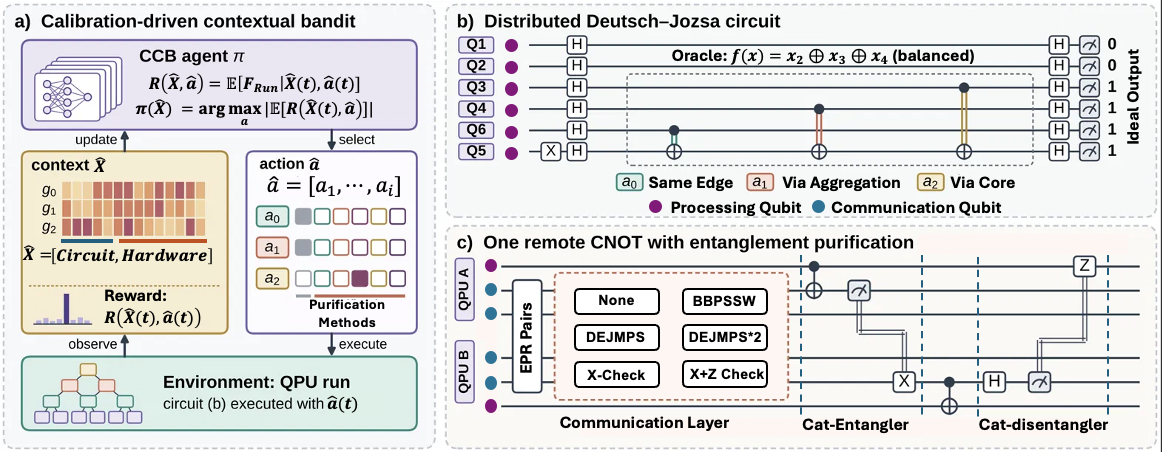}
\caption{CCB model and circuit execution: (a) The CCB takes circuit and hardware features, selects a protocol for each remote gate, observes a circuit reward, and updates its model; (b) six-qubit distributed Deutsch--Jozsa circuit with balanced oracle $f(\mathbf{x})=x_2\oplus x_3\oplus x_4$ and three remote CNOTs along edge, aggregation, and core routes; and (c) a remote CNOT implemented using shared EPR and optional purification approach. $\mathrm{DEJMPS}^2$ and $X+Z$ check denote two-round protocols.}
\label{fig:method}
\end{figure}

We consider a six-QPU fat-tree topology in Fig.~\ref{fig:arch}(a), comprising three edge, two aggregation, and one core switching module. The architecture is mapped onto 48 physical qubits of the IBM \texttt{ibm\_phoenix} superconducting processor (Nighthawk r2), where native couplers emulate optical interconnects, as shown in Fig.~\ref{fig:arch}(c). Each connection uses two communication rails, enabling an auxiliary Bell pair for purification. As illustrated in Fig.~\ref{fig:arch}(b), entanglement between QPUs can be established through edge, aggregation, or core switching paths, requiring progressive entanglement swaps, which degrade end-to-end Bell-pair fidelity. To quantify this path-dependent degradation, Fig.~\ref{fig:arch}(d) presents the connection-infidelity matrix obtained from Bell-pair tomography, revealing heterogeneous errors across QPU pairs and their corresponding hardware paths.

% The connection-infidelity matrix in Fig.~\ref{fig:arch}(d) further reveals heterogeneous errors across QPU pairs due to path-dependent operations. Unlike simplified quantum-channel models with fixed or cumulative noise assumptions, our hardware-mapped implementation captures the combined effects of gate errors, decoherence, and measurement imperfections, providing an experimental testbed without assuming parameterized quantum channels.

We benchmark the framework using the six-qubit Deutsch--Jozsa circuit in Fig.~\ref{fig:method}(b). Its balanced oracle, $f(\mathbf{x})=x_2\oplus x_3\oplus x_4$, requires three remote CNOT gates on $Q_6\!\to\!Q_5$, $Q_4\!\to\!Q_5$, and $Q_3\!\to\!Q_5$, exposing the circuit to different communication errors. Each successful remote CNOT consumes one end-to-end Bell pair, with the selected purification applied beforehand at the communication layer, as shown in Fig.~\ref{fig:method}(c).

% Purification may improve Bell pairs yet harm the circuit through noisy gate operations and post-selection. Its benefit depends on circuit sensitivity, calibrated link quality, and other gate decisions, making fixed or link-local rules unreliable. Testing all $6^n$ combinations after each recalibration is costly both in time and hardware. The RL-based CCB in Fig.~\ref{fig:method}(a) instead learns joint choices from circuit-level feedback.

To select purification for these three remote gates, Purify Smart follows the CCB workflow in Fig.~\ref{fig:method}(a). The agent combines circuit features and hardware calibrations to choose a joint protocol vector. After hardware execution, the measured reward updates its model, enabling subsequent decisions to reflect end-to-end performance.

\textbf{Context and actions.} At run $t$, the CCB observes context and selects actions,
\begin{equation}
\mathbf X_t=[\mathbf x_{1,t}^{\mathsf T},\ldots,\mathbf x_{n,t}^{\mathsf T}]^{\mathsf T}
\in\mathbb R^{n\times14},\qquad
\mathbf a_t=[a_{1,t},\ldots,a_{n,t}]
\in\{0,\ldots,5\}^n.
\label{eq:context}
\end{equation}
Each row $\mathbf x_{g,t}=[\mathbf x_g^{\rm circ},\mathbf x_{g,t}^{\rm hw}]$ contains five circuit and nine hardware features. Circuit features are Pauli-error sensitivities $(S_X,S_Y,S_Z)$, circuit layer, and remote-gate position. A Bell-pair Pauli error $P\in\{X,Y,Z\}$ at gate $g$ propagates as $X$ on its target, $Z$ on its control, or both for $Y$. Sensitivity is defined by
$
S_P^{(g)}=\frac{F_{\mathrm{ref}}-F_p^{(g,P)}}{p}
=F_{\mathrm{ref}}-F_E^{(g,P)},
$
where $F_{\mathrm{ref}}=1$, $F_p^{(g,P)}=(1-p)F_{\mathrm{ref}}+pF_E^{(g,P)}$, and $F_E^{(g,P)}$ is the output fidelity when the error always occurs. Statevector calculations use $p=0.01$; $S_P^{(g)}>0$ indicates degradation. Hardware features include endpoint-qubit $T_1,T_2$ values, link-error probabilities $(p_X,p_Y,p_Z)$, Bell-pair fidelity $F_{\rm Bell}$, and calibration age, refreshed before each run. For each remote gate, $\mathbf a_t$ selects none, BBPSSW, DEJMPS, two-round DEJMPS pumping, an $X$-basis phase check, or two-round bit/phase pumping.

\textbf{Circuit-level reward.} The reward evaluates the complete circuit rather than isolated Bell pairs. For action $\mathbf a_t$, the circuit runs on hardware, yielding $F_{\mathrm{run}}$, the normalized linear-XEB score computed from shots passing all purification checks. Its expected context-dependent reward is modeled by
\begin{equation}
R(\mathbf X(t),\mathbf a(t))=\mathbb E\!\left[F_{\mathrm{run}}\,\middle|\,\mathbf X(t),\mathbf a(t)\right]\approx \frac{1}{M}\sum_{m=1}^{M}f_m\!\big(\pi(\mathbf X(t),\mathbf a(t))\big),
\label{eq:reward}
\end{equation}
Here $M=5$ bootstrapped MLPs use one 32-unit ReLU hidden layer. The encoding $\pi={arg\,max}|\mathbb{E}[R[X(t), a]]|$ pools contexts per protocol; MLPs capture nonlinear joint-action effects. Thompson sampling explores; the greedy policy maximizes mean reward.  Batch policies share a hardware job, the corresponding data are available on GitHub~\cite{Github}.

\section{Results}
\begin{figure}[t!]
\centering
\includegraphics[width=.98\textwidth]{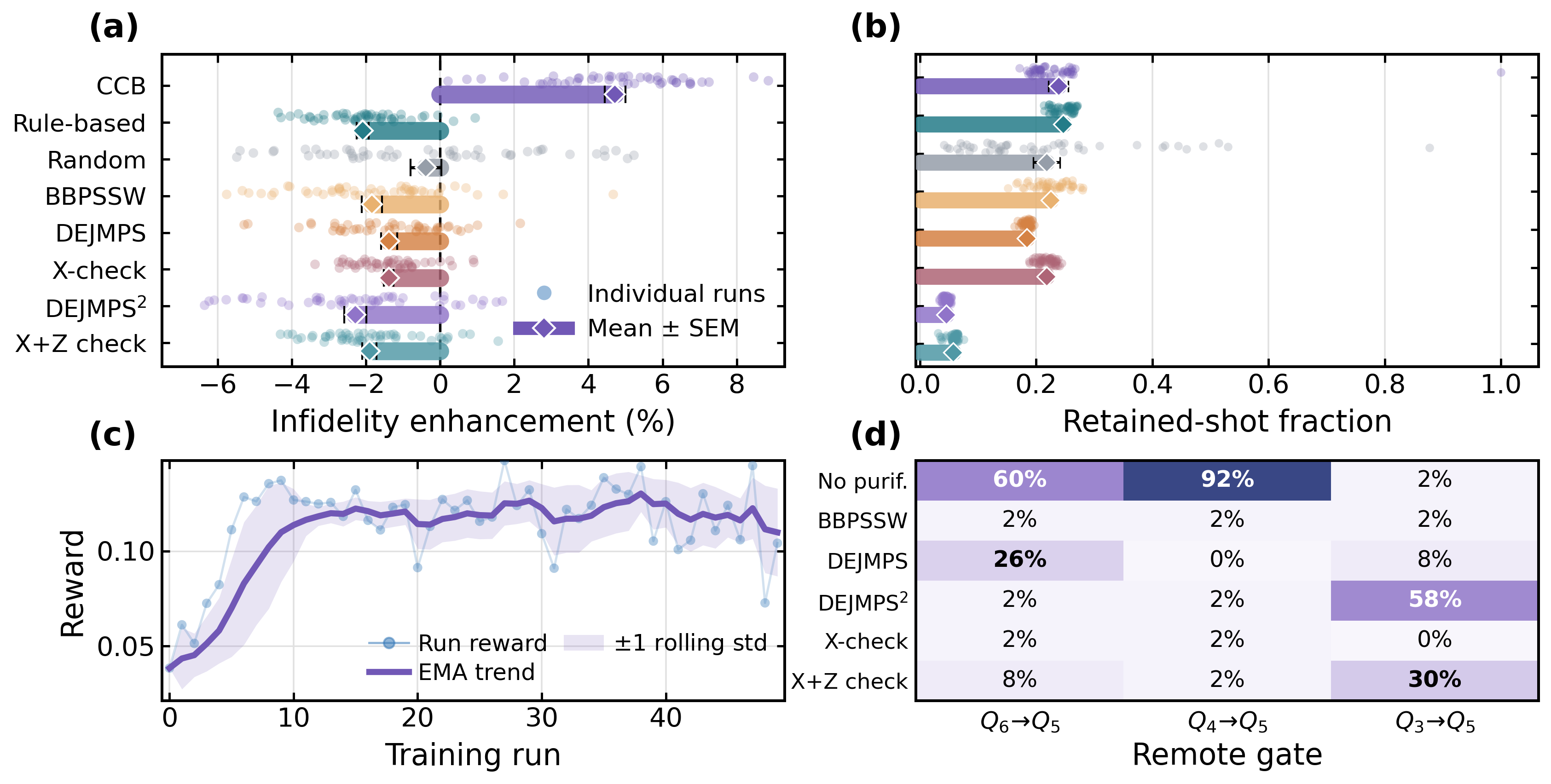}
\caption{Experimental evaluation of adaptive purification: (a) Circuit-infidelity improvement relative to no purification.(b) Post-selection retained-shot fraction, in the policy order of (a). (c) Online exploration reward (points), exponential moving average (EMA), and $\pm1$ seven-run rolling standard deviation (shading). (d) Exploration-stage purification choices by remote gate (each column totals $100\%$). $\mathrm{DEJMPS}^2$ and $X+Z$ are two-round protocols; X-check is an $X$-basis phase check.}
\label{fig:results}
\end{figure}

We perform 50 sequential online-learning runs on the IBM processor, with $10{,}000$ shots per circuit. In every run, the CCB, fixed, random, and rule-based strategies are executed within a single hardware job, so all strategies share the same calibration snapshot, and each is paired with the no-purification circuit of that job. The greedy CCB policy is evaluated in each run from the fourth run onward (47 runs). The first three runs execute diverse protocol vectors that span the action space, giving the reward model enough initial observations to fit before it makes greedy decisions; this avoids committing early to a policy learned from too few hardware samples.

Fig.~\ref{fig:results}(a) shows the paired infidelity improvement, $\Delta I=100(I_0-I_\pi)/I_0$, with $I=1-F_{\mathrm{run}}$. The CCB achieves $\Delta I=4.72\pm0.28\%$, reaching up to $\approx\!8.9\%$ in individual runs.
 It is the only strategy with a positive mean improvement: fixed BBPSSW, DEJMPS, and $\mathrm{DEJMPS}^2$ increase infidelity by $1.84\%$, $1.38\%$, and $2.29\%$, respectively, and the rule-based policy also degrades the circuit ($\approx\!-2\%$). Purifying a noisy link can therefore harm the full computation, because each extra purification adds gates, idle time, and mid-circuit operations; the benefit depends on the joint protocol choice, which the CCB learns directly from circuit-level rewards.

Fig.~\ref{fig:results}(b) shows the post-selection cost: the CCB retains $23.8\%$ of shots, comparable to single-round protocols (e.g., $22.5\%$ for BBPSSW) and well above two-round $\mathrm{DEJMPS}^2$ ($4.5\%$). This shows that the gain comes from deciding where to purify: with the same post-selection budget as uniform protocols, the CCB is the only strategy that turns purification into a net fidelity improvement.

Fig.~\ref{fig:results}(c) shows a rapid reward increase over the first $\approx\!10$ runs, followed by stabilization near $0.12$, consistent with the trained-policy mean of $0.123$. Remaining fluctuations reflect hardware variability and Thompson-sampling exploration. This rapid adaptation is particularly valuable in a QDC, where exhaustive evaluation of all $6^3=216$ joint purification choices would require $\approx\!2.2$ million shots per calibration snapshot. Fig.~\ref{fig:results}(d) reveals strongly gate-dependent exploration: $Q_6\!\to\!Q_5$ and $Q_4\!\to\!Q_5$ remain unpurified in $60\%$ and $92\%$ of runs, respectively, whereas $Q_3\!\to\!Q_5$ predominantly selects $\mathrm{DEJMPS}^2$ ($58\%$) or $X+Z$ ($30\%$). These contrasting decisions demonstrate that purification is not universally beneficial and must account for both circuit sensitivity and link conditions. Together with the measured advantage over other strategies, the results provide evidence for RL-driven, circuit-level optimization as an effective alternative to exhaustive search and isolated link-level decisions.
\section{Conclusion}
We experimentally demonstrated RL-driven entanglement purification by emulation of an optical QDC on superconducting hardware. Using circuit-level hardware rewards, the contextual-bandit agent was the only strategy to improve circuit fidelity over no purification, fixed, random, and rule-based policies through selective purification. These results highlight the importance of circuit-level rather than isolated link-level purification decisions, demonstrating the potential of learning-based entanglement purification for future optical QDCs.

\section{Acknowledgment}
{\footnotesize
This work is supported by the Swedish Research Council (VR) and the UK EPSRC IQN Hub (EP/Z533208/1).\par
}

%------------------------------------------------- References --------------------------------------------------%

\bibliographystyle{opticashort}
\setlength{\multicolsep}{2pt plus 1pt}
\begin{multicols}{2}[\section*{References}]
\footnotesize\raggedright
\setlength{\columnsep}{1.2em}
\bibliography{sample}
\end{multicols}

\end{document}